\documentclass[a4paper,11pt]{article}
\usepackage{jheppub} 
\usepackage{xspace} 
\usepackage{color}
\usepackage{amsmath}
\usepackage{amssymb}
\usepackage{graphicx}
\usepackage{overpic}
\usepackage{colortbl}
\usepackage{subfigure}
\usepackage{dcolumn}
\usepackage{multirow}
\usepackage{sidecap}
\usepackage{longtable}
\usepackage{verbatim}
\usepackage{rotating}
\usepackage{appendix}
\usepackage{booktabs}

\newcommand{\afb}{$A_{\text{FB}}$\xspace}

\arxivnumber{} 

\title{\boldmath Measurements of the $A_{FB}$ and $\sin^2\theta_W^{\mathrm{eff}}$ at Future Circular Electron Positron Colliders with Deep Learning}

\author[a,b]{Libo Liao,}
\author[c,d]{Minqia Li,}
\author[c,d]{Shudong Wang,}
\author[e]{Zhaoling Zhang,}
\author[e]{Xu Gao,}
\author[e]{Weimin Song,}
\author[c]{Shu Han,}
\author[a,1]{Jin Zhang, \note{Corresponding author}}
\author[c,2]{and Gang Li \note{Corresponding author}}

\affiliation[a]{School of Science, Sun Yat-Sen University,\\66 Gongchang Road, Guangming District, ShenZhen, China}
\affiliation[b]{Wuzhou University,\\82 Fumin Third Road, Wanxiu District, Wuzhou, China}
\affiliation[c]{Institute of High Energy Physics, Chinese Academy of Sciences,\\  19B Yuquan Road, Shijingshan District, Beijing, China}
\affiliation[d]{University of Chinese Academy of Sciences, \\19A Yuquan Road, Shijingshan District, Beijing, China}
\affiliation[e]{College of Physics, Jilin University,\\2699 Qianjin Street, Changchun, China}
\emailAdd{liaolb3@mail2.sysu.edu.cn}
\emailAdd{zhangjin5@mail.sysu.edu.cn}
\emailAdd{ligang@ihep.ac.cn}

\abstract{

The $Z$-pole run is a key part of the physics program at future circular electron--positron colliders. It will produce a very large sample of $Z$ bosons, enabling precision electroweak measurements. In this work, we measure the forward--backward asymmetries $A_{FB}$ in $Z$ decays using the AGORA detector simulation, and from these observables we extract the effective weak mixing angle $\sin^2\theta_W^{\mathrm{eff}}$. To improve the efficiency and purity of bottom, charm, and strange quark tagging, we use the ParticleTransformer deep learning architecture. With the resulting tagging performance, we obtain the asymmetry observables and estimate their statistical uncertainties, as well as the corresponding precision of $\sin^2\theta_W^{\mathrm{eff}}$ for unpolarized beams.

Motivated by the SLD experience, we also include beam polarization and simulate longitudinally polarized cross-sections to see how much it helps the $\sin^2\theta_W^{\mathrm{eff}}$ measurement. In addition to statistical precision, we give a qualitative and quantitative account of the main systematic uncertainties and discuss how they affect our results. Our study shows that combining polarization with modern deep learning methods can bring the precision of these electroweak observables at future circular electron--positron colliders to a globally leading level.

}

\begin{document}
\maketitle
\flushbottom
\section{Introduction}

The Standard Model (SM) of particle physics, while remarkably successful, is not a final theory: it fails to explain dark matter, neutrino masses, and the matter–antimatter asymmetry of the universe. These shortcomings strongly motivate the search for physics beyond the Standard Model (BSM), which proceeds along two complementary frontiers: direct searches at high energies, as pursued at the LHC, and precision tests of SM predictions.

Future  Circular Electron-Positron Colliders offer a powerful platform for precision electroweak measurements,  articularly through high-luminosity operation at the $Z$ pole. 
The Circular Electron-Positron Collider (CEPC)~\cite{TDR-D} in China and Future Circular Collider (FCC-ee) at CERN~\cite{FCC:2018evy}, 
for example, include a dedicated $Z$-pole program designed to collect samples far exceeding those recorded at LEP. The broader landscape of proposed electron-positron facilities also includes linear collider designs, such as the International Linear Collider (ILC)~\cite{Behnke:2013lya} and the Compact Linear Collider (CLIC)~\cite{Lebrun:2012hj}, which pursue complementary precision and high-energy physics goals. In this work, we adopt the AGORA detector setup and integrated luminosity described in Section~\ref{sec:detector} as our benchmark. The assumed dataset corresponds to approximately $4\times10^{12}$ produced $Z$ bosons, enabling detailed studies of flavor-specific electroweak observables.


A central observable in this program is the forward-backward
asymmetry, $A_{\mathrm{FB}}^f$, in the process
$e^+e^- \to f\bar{f}$. It is defined as
\begin{equation}
    A_{\mathrm{FB}}^f =
    \frac{\sigma_{\mathrm{F}}^f-\sigma_{\mathrm{B}}^f}
         {\sigma_{\mathrm{F}}^f+\sigma_{\mathrm{B}}^f},
    \label{afb_definition}
\end{equation}
where $\sigma_{\mathrm{F}}^f$ and $\sigma_{\mathrm{B}}^f$ denote the
cross sections for the outgoing fermion $f$ in the forward and
backward hemispheres relative to the incoming electron direction.
For unpolarized beams, neglecting final-state masses and radiative
corrections, the angular distribution can be written as
\begin{equation}
    \frac{1}{\sigma_f}\frac{d\sigma_f}{d\cos\theta}
    =
    \frac{3}{8}\left(1+\cos^2\theta\right)
    + A_{\mathrm{FB}}^f\cos\theta,
    \label{afb_def}
\end{equation}
where $\theta$ is the angle between the outgoing fermion and the
incoming electron. In hadronic decays, the quark direction must be
estimated from reconstructed final-state particles, using a jet
direction or an event axis together with quark--antiquark
discrimination. Flavor-specific measurements therefore require
both the identification of the quark flavor and the assignment
of the quark and antiquark directions.

Measurements at LEP established methods for extracting heavy-flavor
asymmetries using displaced vertices, identified leptons, jet
charge, and related observables~\cite{ALEPH:2005ab,OPAL:1999abx,
OPAL:1997goa,DELPHI:2004wzo}. Their sensitivity depends on the
efficiency and purity of flavor tagging, the probability of
quark--antiquark misidentification, and the control of correlations
and backgrounds. Conventional jet-charge observables compress
charged-particle information into a momentum-weighted sum and
do not fully exploit the particle-identification, displacement,
and inter-particle correlation information available within a jet.
These limitations motivate the development of more powerful
identification methods, particularly for charm and strange jets.
The resulting flavor and charge information can be combined with
angular-distribution fits to extract the corresponding asymmetries.

In this study, we employ the ParticleTransformer
(ParT)~\cite{ParT}, the state of the art deep-learning architecture that represents a
jet as a set of particles and incorporates pairwise particle
information through its attention mechanism. Previous studies
have demonstrated its potential for jet flavor tagging and
quark--antiquark discrimination~\cite{Liang:2023wpt}. Building on
this approach, we use a joint flavor and charge identification
strategy to exploit the complementary information carried by
particle kinematics, particle identities, and displaced decay
signatures. Here, charge identification refers to distinguishing
a quark jet from its antiquark counterpart. We investigate how
this joint identification improves the sensitivity to
$A_{\mathrm{FB}}^b$, $A_{\mathrm{FB}}^c$, and
$A_{\mathrm{FB}}^s$ under the assumed AGORA experimental conditions.

The flavor-specific asymmetries also provide sensitivity to the
effective weak mixing angle,
$\sin^2\theta_W^{\mathrm{eff}}$. At the $Z$ pole, the asymmetry
for pure $Z$ exchange is related to the fermion coupling
asymmetry parameters by~\cite{PDG}
\begin{equation}
    A_{\mathrm{FB}}^{0,f}
    = \frac{3}{4}\mathcal{A}_e\mathcal{A}_f,
    \qquad
    \mathcal{A}_e
    = \frac{2g_V^e g_A^e}{(g_V^e)^2+(g_A^e)^2},
    \qquad
    \mathcal{A}_f
    = \frac{2g_V^f g_A^f}{(g_V^f)^2+(g_A^f)^2},
    \label{afb_sin2}
\end{equation}
where $i=e,f$ denotes the electron or the final-state quark,
$T_3^i$ is the third component of weak isospin, and $Q_i$
is the electric charge in units of the positron charge.

At tree level, the weak mixing angle is universal across
fermion species. In this study, we extract
$\sin^2\theta_W^{\mathrm{eff}}$ separately from the
$b$-, $c$-, and $s$-quark forward-backward asymmetries.
For each extraction, we use the effective-coupling
parameterization
\begin{equation}
    g_V^i = T_3^i - 2Q_i\sin^2\theta_W^{\mathrm{eff}},
    \qquad
    g_A^i = T_3^i,
    \label{effective_couplings}
\end{equation}
In each channel, the same angle parameter enters both the electron and quark couplings. The three channels are analyzed separately, yielding channel-specific determinations of $\sin^2\theta_W^{\mathrm{eff}}$ and their respective projected uncertainties; no combined extraction across flavor channels is performed. Since this work is a projected-precision study, higher-order corrections are not the primary concern here, and a combined extraction would require process-dependent corrections beyond the present scope. 


The baseline sensitivity study assumes unpolarized beams.
We additionally consider an idealized scenario with longitudinally
polarized electron beams to assess the potential impact of
polarization on the electroweak measurements. The SLD experiment
demonstrated the sensitivity of the left-right cross-section
asymmetry to the electron coupling parameter
$\mathcal{A}_e$~\cite{SLD:1993caf,Brau:1999bg}. For an unpolarized
positron beam and electron samples with equal and opposite
longitudinal polarizations of magnitude $|P_e|$, the luminosity
normalized asymmetry at the $Z$ pole satisfies
\begin{equation}
    A_{\mathrm{LR}}^{\mathrm{meas}}
    =
    \frac{\sigma(-|P_e|)-\sigma(+|P_e|)}
         {\sigma(-|P_e|)+\sigma(+|P_e|)}
    =
    |P_e|\mathcal{A}_e,
    \label{alr_def}
\end{equation}
in the pure $Z$ approximation, with positive polarization denoting
a right-handed electron beam~\cite{Moortgat-Pick:2005jsx}.
This observable provides complementary sensitivity to the effective
weak mixing angle without depending on the final-state coupling
parameter $\mathcal{A}_f$, although its precision depends on
polarization calibration and relative luminosity control.
The polarized scenario is treated as an additional physics
benchmark rather than an assumption of the AGORA baseline.

We evaluate the sensitivity of flavor-specific electroweak
measurements with ParT-based joint flavor and charge
identification, assuming the AGORA detector setup and
the projected $Z$-boson sample. Specifically, we estimate
the precision of $A_{\mathrm{FB}}^b$, $A_{\mathrm{FB}}^c$,
and $A_{\mathrm{FB}}^s$ and of
$\sin^2\theta_W^{\mathrm{eff}}$ extracted separately from
each channel, considering both an unpolarized baseline
and a hypothetical polarized-beam scenario.

The paper is organized as follows.
Section~\ref{sec:detector} describes the AGORA detector setup,
the luminosity assumptions, and the simulation framework.
Section~\ref{sec:selection} presents the event selection and
background suppression.
Section~\ref{sec:flavor_charge} details the joint flavor and
charge identification algorithm.
Section~\ref{sec:afb_results} presents the projected measurement
sensitivities.
Finally, Section~\ref{sec:conclusion} summarizes the results
and their implications.

\section{Detector, software, and Monte Carlo samples}
\label{sec:detector}
The study is based on the AGORA detector as documented in the CEPC Technical Design Report~\cite{TDR-D}. The detector operates within a 3 Tesla superconducting solenoid and integrates a silicon pixel vertex detector, an inner silicon tracker, and a large Time Projection Chamber (TPC) for main tracking. The TPC provides $dN/dx$ 
measurements, enabling excellent particle identification (PID) for $K/\pi$ separation up to 20~GeV. An outer silicon tracker, based on AC-coupled Low-Gain Avalanche Diode technology, provides both position and time measurements, which is complimentary to $dN/dx$ approach around 1~GeV. These subsystems collectively deliver exceptional tracking and momentum resolution, which is better than 0.3\% in the barrel region. The calorimeter system consists of a high-resolution Bismuth Gemanate crystal Electromagnetic Calorimeter with energy resolution of approximately $3\%/\sqrt{E(\text{GeV})} \oplus 1\%$, and a glass-scintillator sampling Hadronic Calorimeter with energy resolution of approximately $30\%/\sqrt{E(\text{GeV})}\oplus 4\%$, both optimized for the Particle Flow Algorithm approach~\cite{Guo:2024yeh} to achieve superior jet energy resolution. The detector is completed by a muon system embedded in the return yoke and dedicated luminosity calorimeters. This design has undergone rigorous international review and represents a significant advancement in instrumentation for precision electroweak measurements.

The Monte Carlo (MC) samples used in this study are generated with WHIZARD~1.9.5~\cite{whizard195}, with parton showering and hadronization performed by PYTHIA 6~\cite{Pythia}. The generated events are processed through the full detector simulation and reconstruction chain corresponding to the reference configuration in Ref.~\cite{TDR-D}. The reconstructed particle-flow objects are clustered into jets using the exclusive $e^+e^-$ $k_t$ algorithm~\cite{Catani:1991hj}, implemented in FastJet~\cite{Cacciari:2011ma}. Each event is clustered into exactly two jets. 

\section{Event selection and background suppression}
\label{sec:selection}
Hadronic $Z$ decays typically exhibit a back-to-back two-jet topology and a higher charged-particle multiplicity than leptonic decays. These features allow efficient signal selection and background suppression.

The expected event yields for the signal and the potential backgrounds are determined by the respective branching fractions of the $Z$ boson. As summarized in Table~\ref{tab:z_br}, the hadronic decay channels ($Z \to q\bar{q}$, where $q=u,d,s,c,b$) constitute the overwhelming majority ($\sim 70\%$) of all $Z$ decays. The primary potential background for this analysis arises from $Z \to l^+l^-(l=e,\mu,\tau)$ events, which has a branching fraction of $\sim 10\%$. Moreover, the another potential background comes from two-photon collision which have a large cross section.
In this context, other four-fermion backgrounds are negligible due to their small cross sections and distinct event topologies.

\begin{figure}[htbp]
    \centering
    \includegraphics[width=0.5\linewidth]{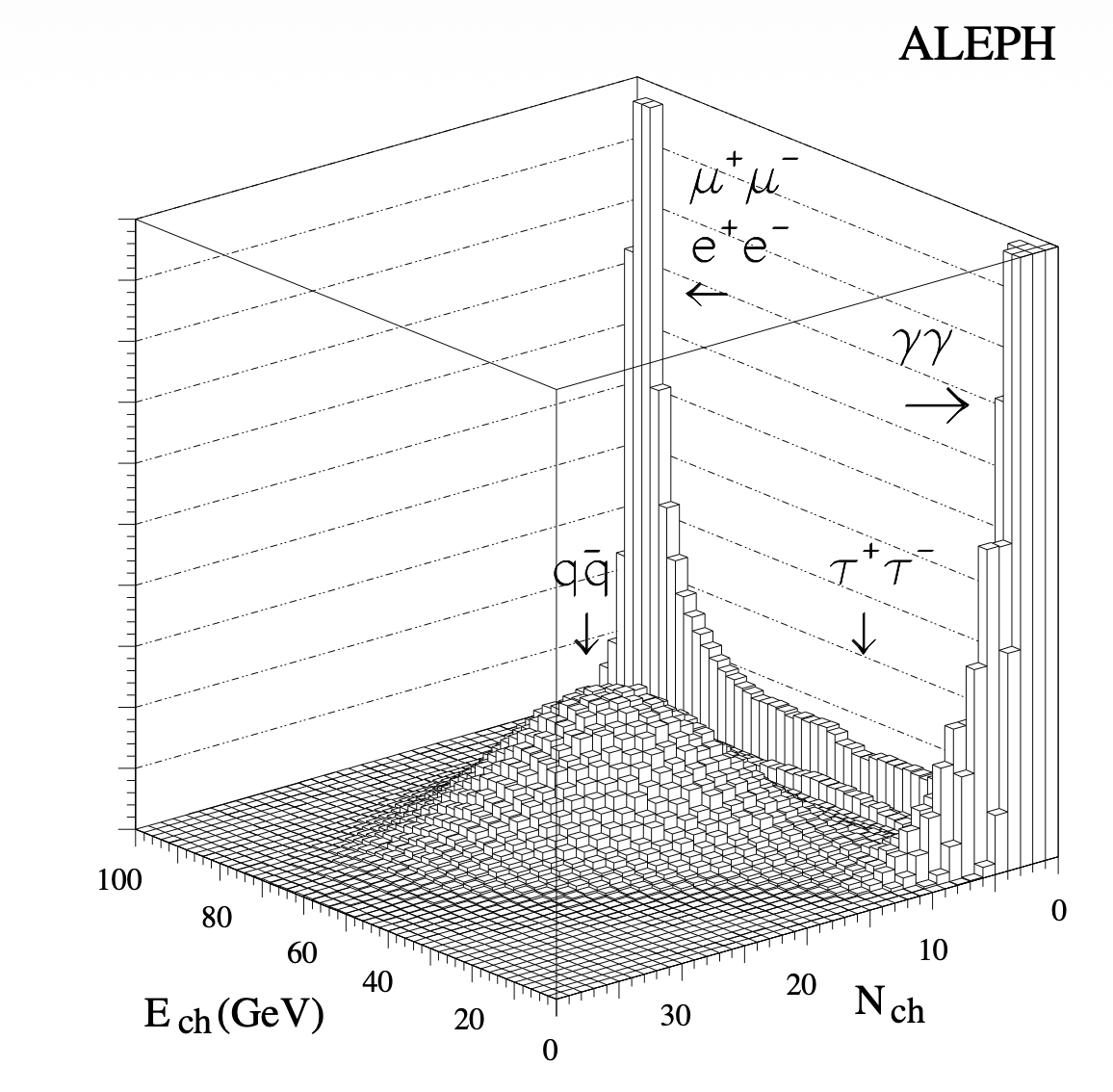}
    \caption{Multiplicity vs. the energy of charged tracks used for background rejection in simulated $e^+e^- \to Z \to q\bar{q}$ (signal), and $Z \to l^+l^-$ and $\gamma\gamma^*\to \text{hadrons}$ (background) events at $\sqrt{s} = m_Z$.}
    \label{fig:cutbkg}
\end{figure}

\begin{table}[htbp]
\centering
\caption{Relevant branching fractions, cross sections, and expected event yields of the $Z$ boson at the Z-pole energy~\cite{PDG} based on tree-level without initial state radiation.}
\label{tab:z_br}
\begin{tabular}{lccc}
\toprule\toprule
Decay Mode & Branching Fraction (\%)& Cross Section (nb)  & Expected Event Yields \\
\midrule
$Z \to \text{hadrons}$ & 69.911 $\pm$ 0.056 & 39.6 & $3.96\times 10^{12}$\\
$Z \to e^+e^-$ & 3.363 $\pm$ 0.004  & 1.98 & $1.98\times 10^{11}$\\
$Z \to \mu^+\mu^-$ & 3.366 $\pm$ 0.007 & 1.98& $1.98\times 10^{11}$\\
$Z \to \tau^+\tau^-$ & 3.370 $\pm$ 0.008 & 1.98& $1.98\times 10^{11}$\\
\bottomrule\bottomrule
\end{tabular}
\end{table}
Although leptonic $Z$ decays and two-photon interactions can contribute to the background, they could be effectively separated from the hadronic $Z$ decays as shown in Fig.~\ref{fig:cutbkg} (the figure is originated from reference~\cite{ALEPH:2005ab}) in the two-dimensional space of charged particle multiplicity and track energy. Leptonic events, such as $e^+e^-$ and $\mu^+\mu^-$, are predominantly concentrated in the high-momentum, low-multiplicity region. In contrast, $\tau^+\tau^-$ events populate the intermediate-momentum region, also with low multiplicity. 
In this context, two-photon collision events are not included in the simulated samples used in this study since their huge cross section, but it was full discussed in reference~\cite{ALEPH:2005ab}. The two-photon collision, located in low multiplicity and low-momentum region, could be reduced efficiently. The number of charged tracks ($N_{\text{ch}}$) greater than 8 and the energy of all charted tracks ($E_{ch}$) is required to be larger than 20 GeV are leveraged in the event selection, as detailed in Table~\ref{tab:cutflow}. Therefore, thanks to the effective suppression of leptonic and two-photon backgrounds, a high-purity sample of $Z\to q\bar{q}$ events can be obtained with a simple event selection. Within the selected hadronic sample, distinguishing quark flavors and identifying quark versus antiquark jets remain essential for measuring flavor-specific asymmetries, motivating the joint flavor and charge identification approach described below.

\begin{table}[htbp]
\centering
\caption{Summary of event selection. The columns represent the different quark flavors ($b\bar{b}$, $c\bar{c}$, $s\bar{s}$, $u\bar{u}$, $d\bar{d}$) and $\tau^+\tau^-$ background, and absolute efficiency changes (\%). }
\label{tab:cutflow}
\begin{tabular}{lcccccc}
\toprule\toprule
    & $b\bar{b}$ & $c\bar{c}$ & $s\bar{s}$ & $u\bar{u}$ & $d\bar{d}$ & $\tau^+\tau^-$ \\
\midrule
Total  & 100 &  100& 100 & 100 & 100 & 100 \\
$E_{ch}>20 $ GeV & 99.50 & 98.95 & 96.97 & 98.75 & 97.94 & 78.31 \\
$N_{ch}>8$ & 98.87 & 97.15 & 91.96 & 94.95 & 93.99 & 0.0004 \\
\bottomrule\bottomrule
\end{tabular}
\end{table}

\section{Joint flavor and charge identification of a jet}
\label{sec:flavor_charge}
To overcome the limitations of traditional jet charge methods, we employ the ParT architecture for joint flavor and charge identification. The following subsections describe the dataset, input features, network configuration, and performance of the algorithm.
 
\subsection{The data sets}
Following the event generation and jet reconstruction procedures described in Sec.~\ref{sec:detector}, jets from the five $Z\to q\bar{q}$ decay modes are assigned to ten flavor-charge categories, corresponding to $q=u,d,s,c,b$ and their antiquarks.

The jet distributions in \(\cos\theta\) are non-uniform and depend on the flavor--charge category. If used directly for training, these distributions could provide an indirect source of label information and bias the classifier response. To eliminate this effect, the training sample is resampled separately for each category so that all categories have a common uniform \(\cos\theta\) distribution. In each \(\cos\theta\) bin, a fixed number of jets is randomly selected.

For each jet, the input features can be grouped into four categories: kinematic variables (e.g., four-momentum, $p_T$, and angular coordinates), track impact parameters ($D_0$, $Z_0$) and their significances, PID and charge information, and calorimeter information from the ECAL and HCAL regions. 

In addition, a derived variable ``prob'' is constructed from the impact parameter significances to provide a combined measure of track displacement significance. 
Its definition, along with the complete set of input variables, is summarized in Tab.~\ref{tab:inputvariables}.

\begin{table}[thbp]
    \centering
    \caption{Variables used in the deep learning algorithms. }
    \begin{tabular}{cl}
    \toprule
    \toprule
        Variable & Definition \\
    \midrule
        $\cos\theta$ & cosine of polar angle of particle \\
        $\phi\sin\theta$ & azimuth angle times sine of polar theta of particle \\
        \midrule
        $\Delta R$ & $\sqrt{ \delta\theta^2  + \delta \phi^2}$, angular separation between the particle and the jet axis \\
        PID & particle ID \\
        $E$ & energy of a particle \\
        $Q$ & electric charge of a particle \\
        $\log E$ & logarithm of the particle's energy\\
        $\log P$ &logarithm of the particle's momentum\\
        $p_T$ & transverse momentum of a particle \\
        $D_0$ & impact parameter of a track in the r-$\phi$ plane  \\
        $Z_0$ & impact parameter of a track along the $z$ axis \\
        $D_0/\sigma_{D_0}$ & significance of the impact parameter in the r-$\phi$ plane \\
        $Z_0/\sigma_{Z_0}$ & significance of the impact parameter along  the $z$ axis  \\
        prob & $\displaystyle \int_{\chi^2}^{\infty} p(x, N=2) \, dx$, 
           where $\chi^2 = (D_0/\sigma_{D_0})^2 + (Z_0/\sigma_{Z_0})^2$\\
        $N_\text{ECal}$ & Number of clusters of a PFO that fall into the ECAL region\\
        $N_\text{HCal}$ & Number of clusters of a PFO that fall into the HCAL region\\
        $E_\text{ECal}$ & Total energy sum of clusters of a PFO in the ECAL region\\
        $E_\text{HCal}$ & Total energy sum of clusters of a PFO in the HCAL region\\
    \bottomrule
    \bottomrule
    \end{tabular}
    \label{tab:inputvariables}
\end{table}

\subsection{Deep learning algorithms and configuration}

The joint flavor and charge identification in this analysis is performed using the ParT architecture~\cite{ParT}, which extends the transformer framework with pairwise particle-level interactions to effectively model jet substructure.

The network takes the particle-level features listed in Table~\ref{tab:inputvariables} as inputs. The particle embedding network has dimensions $(128,512,128)$. For each particle pair, four kinematic interaction variables are embedded through a pair embedding network with dimensions
$(64,64,64)$ and incorporated into the attention mechanism. The transformer backbone consists of eight particle-attention blocks, each with eight attention heads and an embedding dimension of 128. GELU activation functions~\cite{gelu} are used in the embedding networks and transformer feed-forward components.

The particle representations are aggregated through two class-attention blocks. Dropout~\cite{dropout}, attention dropout, and activation dropout are $0.2$, $0.1$, and $0.1$, respectively, in these two blocks. The resulting class representation is passed directly to a linear output layer with ten neurons, corresponding to the ten flavor-charge categories, without additional fully connected hidden layers.

\subsection{Training and evaluation}

The network is trained using categorical cross-entropy loss and the Adam optimizer~\cite{adam}, with a batch size of 512 and an initial learning rate of $10^{-4}$. The total number of jets is 7,000,000. The full data-set is split into training, validation, and test samples according to the fraction of 5:1:1. The monitoring of loss and accuracy on training and validation shows that the algorithm converges well and there is no obvious over-training.

\subsection{Joint flavor and charge identification performance}

\begin{figure}[htbp]
    \centering
    \includegraphics[width=0.8\linewidth]{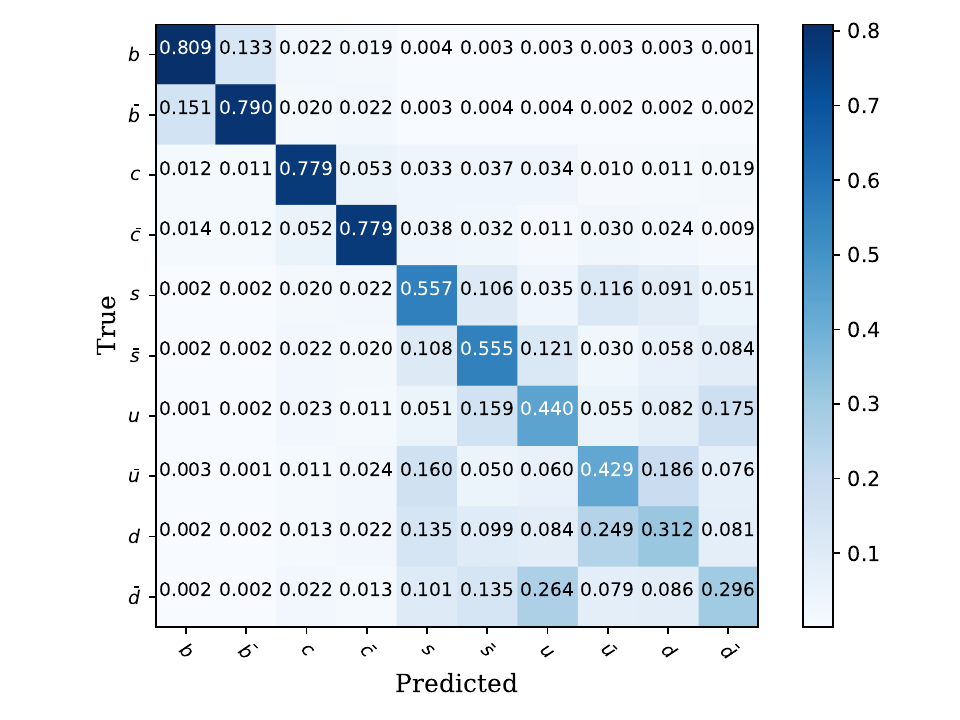}
    \caption{
        Confusion matrix for 10-class jet charge classification ($b$, $\bar{b}$, $c$, $\bar{c}$, $s$, $\bar{s}$, $u$, $\bar{u}$, $d$, $\bar{d}$). The performance is comparable to the report~\cite{Liang:2023wpt}.
    }
    \label{fig:jet_charge_cm}
\end{figure}

After training, the model achieves high classification performance. As shown in Fig.~\ref{fig:jet_charge_cm}, the flavor identification accuracy exhibits a clear and expected hierarchy: $b>c>s>u,d$-quarks, which is similar to the report~\cite{Liang:2023wpt}.

Confusion between $b$ and $\bar{b}$ jets can arise from neutral-$B$ meson mixing and cascade decays, which can dilute the correlation between the observed decay-product charges and the initial quark identity~\cite{ALEPH:2005ab,BABARFlavorOscillations,SLDLeptonTag,LHCbOppositeSideTagging}.

Charm-hadron decay products also carry information about the initial $c/\bar{c}$ identity. In particular, the charges
of identified kaons and the net charge of displaced vertices have been used to distinguish charm quarks from antiquarks~\cite{SLDVertexKaonTag}. The effectiveness of these observables depends on the decay modes and the available PID and tracking information.

For strange jets, charge identification exploits correlations between the initial quark and identified strange hadrons, particularly energetic charged kaons~\cite{SLDStrangeAsymmetry}. Additional strange-particle production during fragmentation can lead to incorrect assignments, while reconstructed $K_S^0$ mesons do not by themselves distinguish $s$ from $\bar{s}$. These effects make PID and the treatment of fragmentation important for strange-jet charge identification~\cite{SLDStrangeAsymmetry}.

The following sections describe how flavor cross-contamination and quark--antiquark misidentification are accounted for when extracting $A_{\mathrm{FB}}$ and determining $\sin^2\theta_W^{\mathrm{eff}}$ separately in each flavor channel.

\section{Statistical analysis}
\label{sec:afb_results}
In this section, we optimize the tagging working points and evaluate the statistical precision of $A_{\mathrm{FB}}$ and $\sin^2\theta_W^{\mathrm{eff}}$ separately in the $b$, $c$, and $s$ channels.

\subsection{Determination of working points}
To further enhance the measurement, we replace the traditional jet charge estimator with a ParT-based algorithm. The ParT output provides a ten-dimensional observable. For a given flavor, e.g., bottom jets, a working point is defined by applying a cut on this ten-dimensional variable to optimize the statistical precision of the measured $A_{\text{FB}}^b$.

The working point is chosen to maximize the overall jet charge identification performance, weighted by the production cross sections, according to the following figure of merit (FoM)~\cite{Valassi:2019uhy}:
\begin{equation}
\begin{aligned}
\text{FoM} &= \sum_i \sigma_i \times \epsilon_i \times \rho_i \times 
\left( \frac{1}{\sigma_i} \frac{\partial \sigma_i}{\partial A_{\text{FB}}} \right)^2 \\
&= \sum_i \epsilon_i \times \rho_i \times 
\frac{1}{\sigma_i} \left( \frac{8}{3} \cos \theta_i \right)^2,
\label{eq:fom}
\end{aligned}
\end{equation}
where the sum runs over bins in $\cos\theta$; $\epsilon_i$, $\rho_i$, and $\sigma_i$ denote the selection efficiency, purity, and cross section in the $i$-th bin, respectively.

\begin{figure}[htbp]
    \centering
    \includegraphics[width=0.8\linewidth]{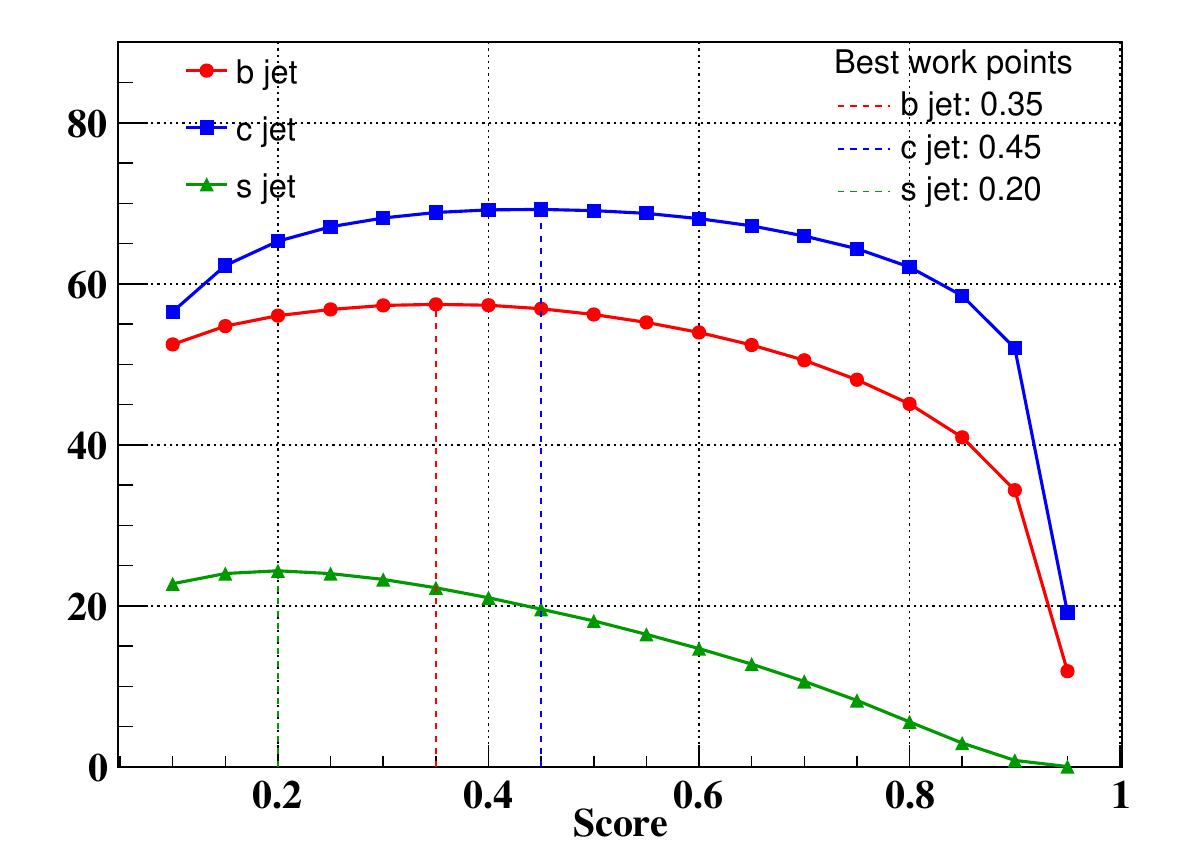}
    \caption{Working point scan of joint flavor and charge identification for $b$, $c$, and $s$ jet. The figure of merit (FoM) is shown as a function of the selection threshold on the ParT-based joint flavor and charge identification output. The optimal working points are 0.35 for $b$, 0.45 for $c$, and 0.2 for $s$, as indicated by the vertical dashed lines.}
    \label{fig:workpoint}
\end{figure}

Figure~\ref{fig:workpoint} presents the scan results for $b$, $c$, and $s$ jets. The optimal working points are identified at 0.35 for $b$-jets, 0.45 for $c$-jets, and 0.2 for $s$-jets, respectively. The results are consistent with expectation. The lower threshold adopted for $s$ jets retains more signal jets, balancing signal efficiency against the substantial light-flavor contamination. This trade-off is particularly important for strange-jet identification, where separating the signal from $u$ and $d$ jets is challenging.

\subsection{Efficiency curves in joint flavor and charge identification}
\begin{figure}[htbp]
    \centering
    \subfigure[]{\includegraphics[width=0.3\textwidth]{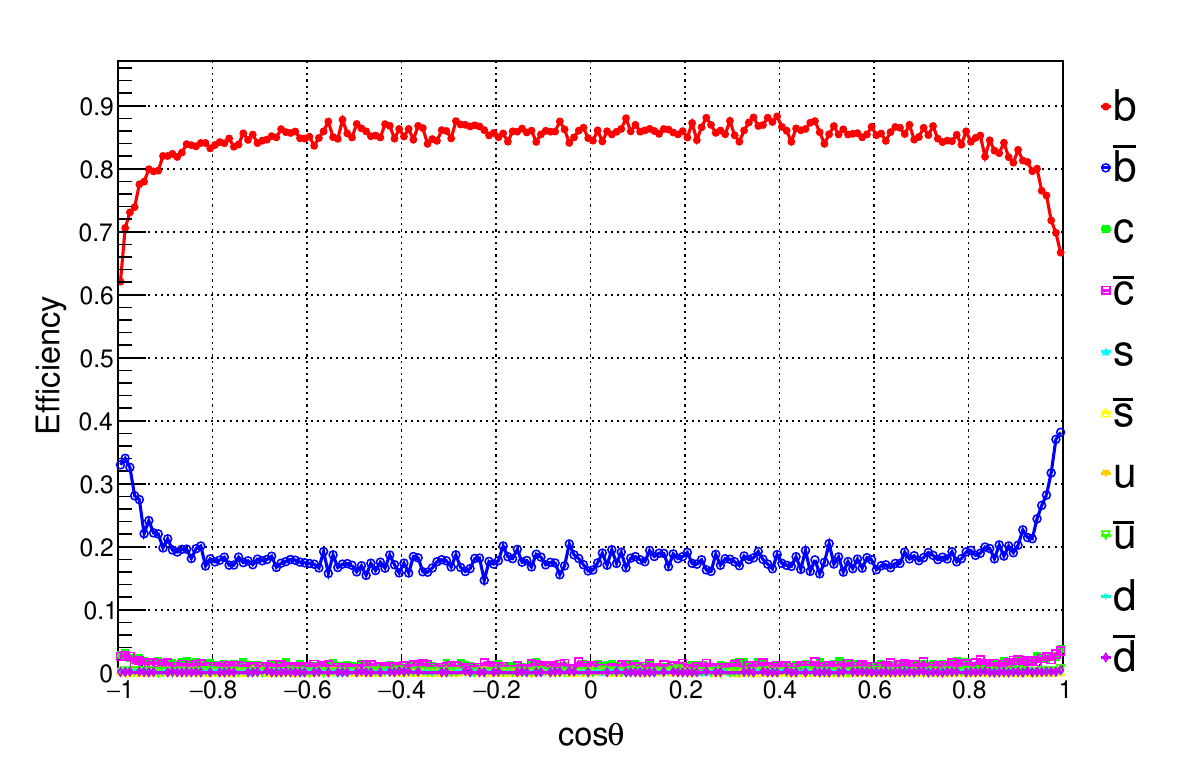}\label{gbeffi}}
    \subfigure[]{\includegraphics[width=0.3\textwidth]{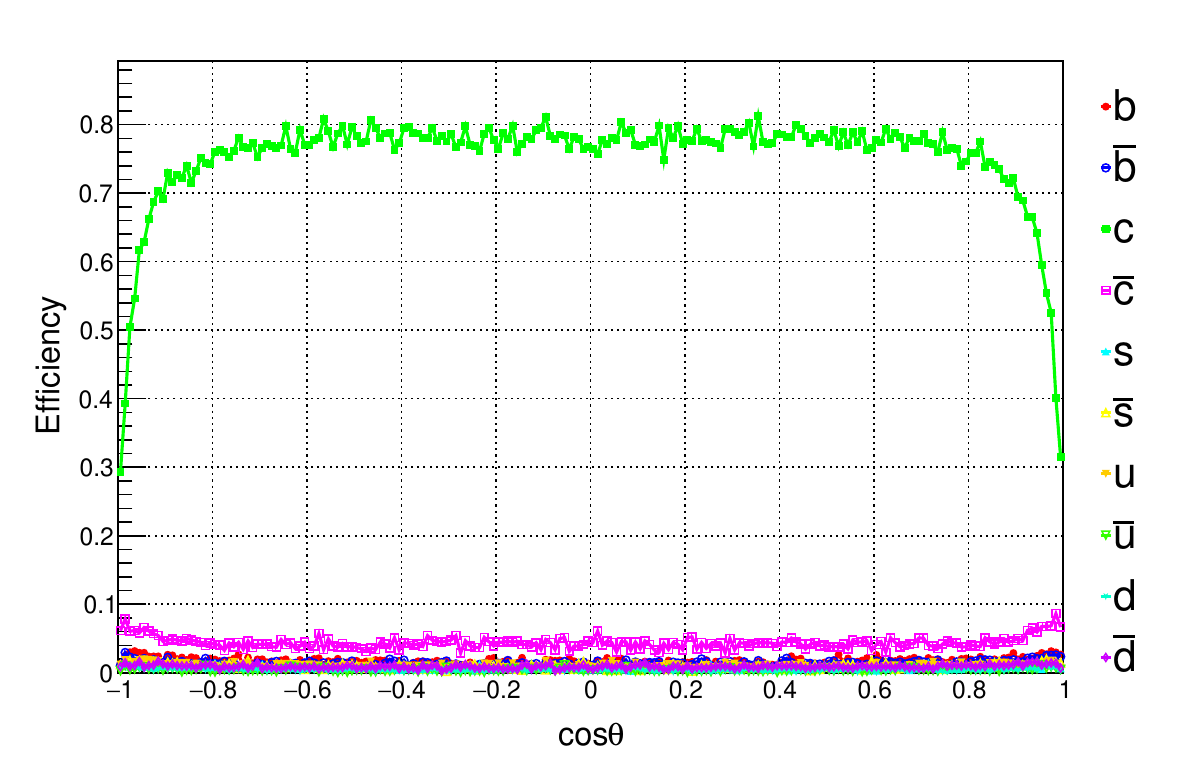}\label{gceffi}}
    \subfigure[]{\includegraphics[width=0.3\textwidth]{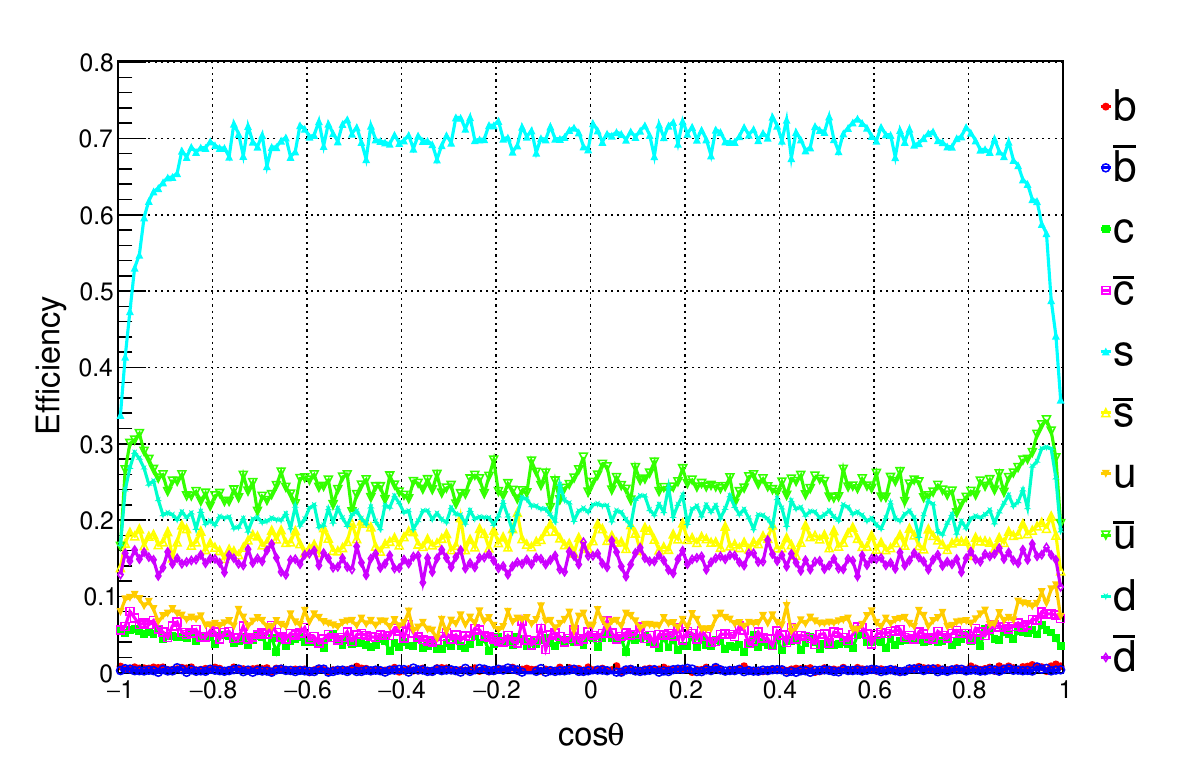}\label{gseffi}}
    \caption{Selection efficiency vs. $\cos{\theta}$ for ten jet flavors ($b, \bar{b}, c,\bar{c},s,\bar{s},u,\bar{u},d,\bar{d}$) at a given working point. \subref{gbeffi}, \subref{gceffi}, and \subref{gseffi} show the efficiencies for tagging $b$ jets, $c$ jets, and $s$ jets, respectively, where in each case the designated flavor is taken as signal and all other nine flavors as background.}
    \label{fig:global-efficiency}
\end{figure}

\begin{figure}[htbp]
    \centering
    \subfigure[]{\includegraphics[width=0.3\textwidth]{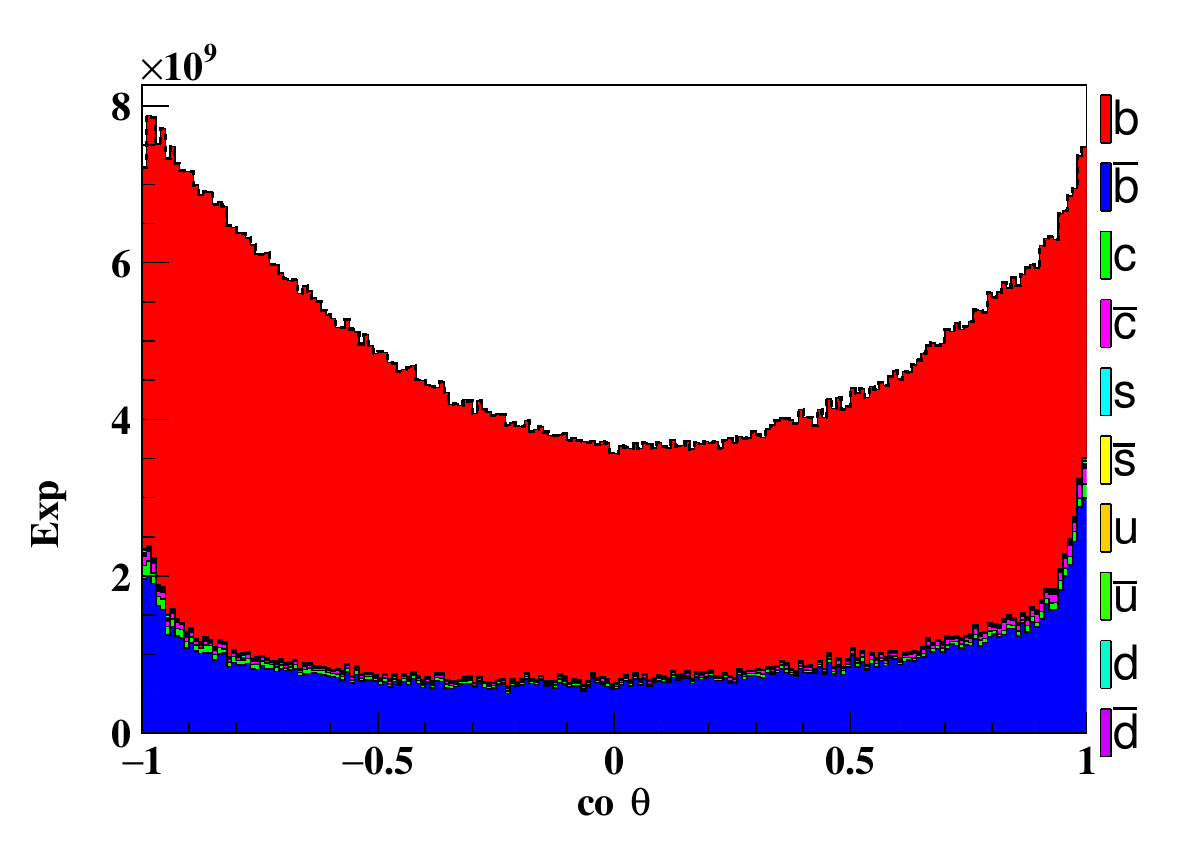}\label{gbevent}}
    \subfigure[]{\includegraphics[width=0.3\textwidth]{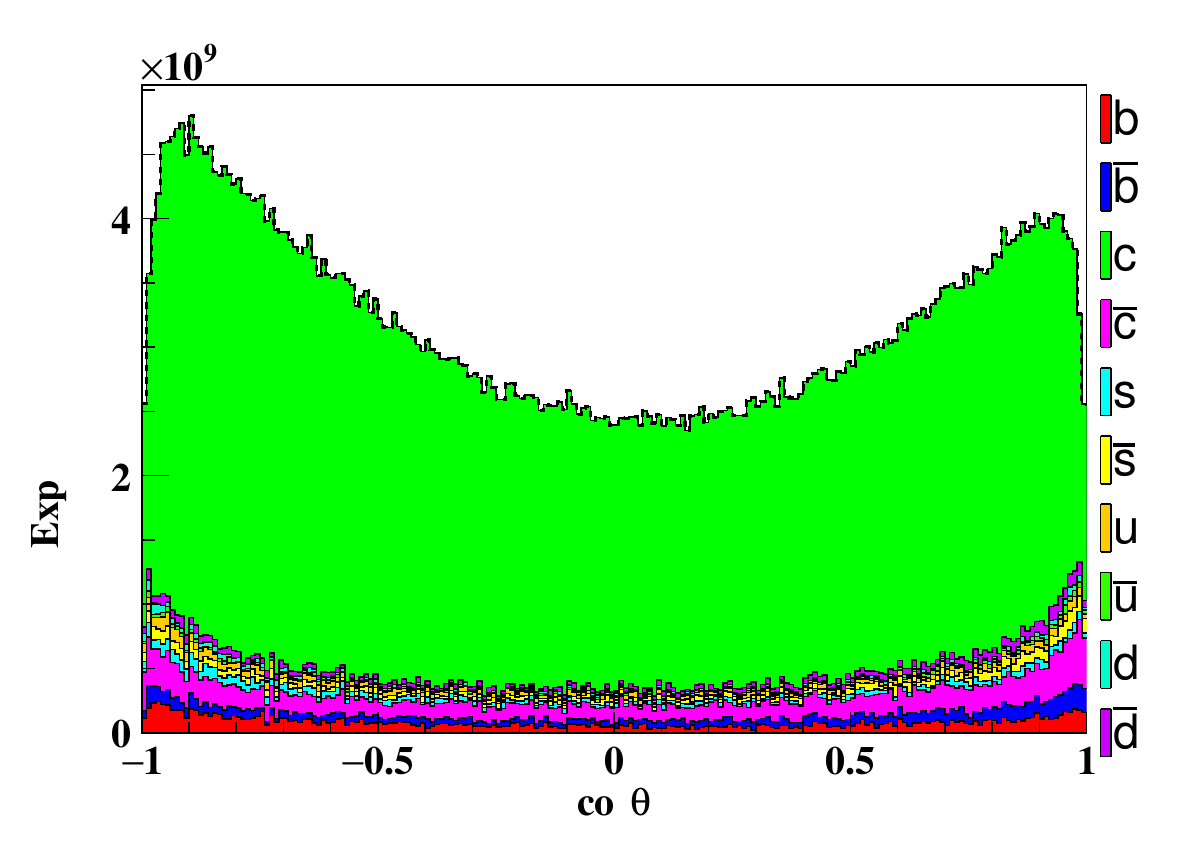}\label{gcevent}}
    \subfigure[]{\includegraphics[width=0.3\textwidth]{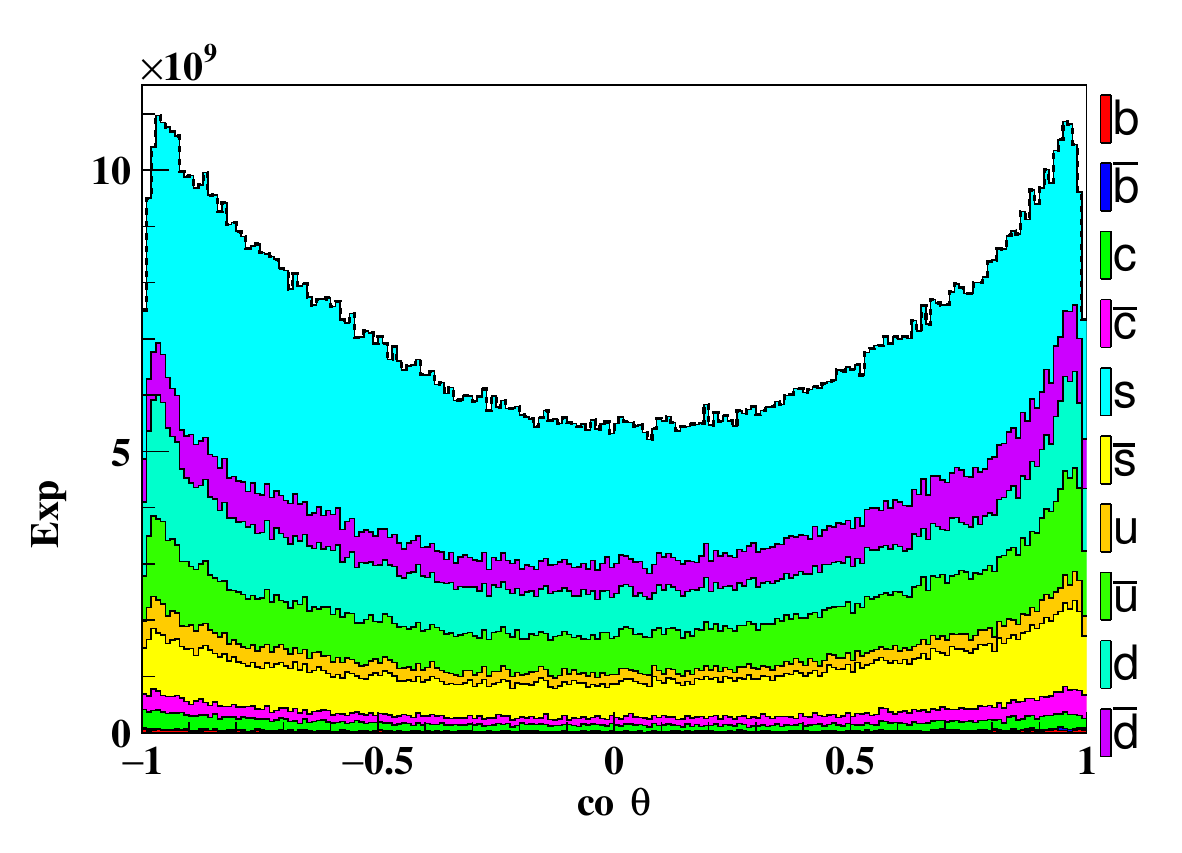}\label{gsevent}}
    \caption{Expected events vs. $\cos{\theta}$ for ten jet flavors ($b, \bar{b}, c,\bar{c},s,\bar{s},u,\bar{u},d,\bar{d}$) at a given working point. \subref{gbevent}, \subref{gcevent}, and \subref{gsevent} show the survived events of the $b$ tagging, $c$ tagging, and $s$ tagging, respectively, where in each case the designated flavor is taken as signal and all other nine flavors as background.}
    \label{fig:global-event}
\end{figure}

With the chosen working points, we characterize the performance of the joint flavor and charge identification algorithm, which will be used in the extraction of observables. Figure~\ref{fig:global-efficiency} and Fig.~\ref{fig:global-event} show the selection efficiency distribution and expected events  versus $\cos{\theta}$ with a given working point. The results are identical with the its from the confusion matrix. The $b$ quark signal exhibits significant separation from other quark flavors but suffers from irreducible contamination from $\bar{b}$ quarks. $c$ quarks can be effectively identified against both other flavors and $\bar{c}$ backgrounds. $s$ quark identification proves considerably more challenging, with light-flavor quarks ($u$, $d$) constituting the dominant background source.

\subsection{Measurement of \afb}
The expected number of events for reconstructed flavor $j$ in bin $i$ is:
\begin{equation}
N^{\mathrm{exp}}_{i,j}=
\mathcal{L}\sum_{k}\sigma_{i,k}\epsilon_{i,j,k},
    \label{afbequ-gli}
\end{equation}

\begin{equation}
    \sigma_{i,k}=(1+\cos^2\theta_{i} +\frac83A_{FB,k}\cos\theta_{i})\Delta,
    \label{crosssection}
\end{equation}
where \(i\) is the bin index, $\sigma_{i,k}$ is the cross section in $i$th bin, $j=\{b, c,s,u,d\}$, $k=\{b, \bar{b}, c,\bar{c},s,\bar{s},u,\bar{u},d,\bar{d}\}$, \(\theta_i\) is the central value of \(\theta\) in the \(i\)-th bin, $\mathcal{L}$ is the integrated luminosity, $\Delta$ is the bin size, \(\epsilon_{j,k}\) is the efficiency of a $k$-jet is selected as $j$-jet in $i$th bin,  $N^{\rm exp}_{i,j}$ is the observed numbers of $j$-quark in $i$th bin. 
$A_{\text{FB}}$ could be extracted via a binned maximum likelihood fit to the $\cos\theta$ distribution of tagged jets.
All non-target flavor-charge categories, including the corresponding antiquark category, are treated as fixed backgrounds, with their normalizations and angular distributions held at their nominal values. The likelihood is defined as:
\begin{equation}
    \mathcal{L} (A_{FB,j}, N^{\mathrm{prod}}_{j} ) =\prod_{i} \frac{ \mu_{i,j}^{ n_{i,j} } e^{-\mu_{i,j} } } { n_{i,j}! },
    \label{afblikelihood}
\end{equation}
where $n_{i,j}$ and $\mu_{i,j}=N_{i,j}^{\mathrm{exp}}$ are the observed and expected numbers of events in the $i$th bin, respectively. It's natural that $N^{\rm prod}_{j}=\sum_{i}\mu_{i,j}$.

\begin{figure}[htbp]
    \centering
    \subfigure[]{\includegraphics[width=0.3\textwidth]{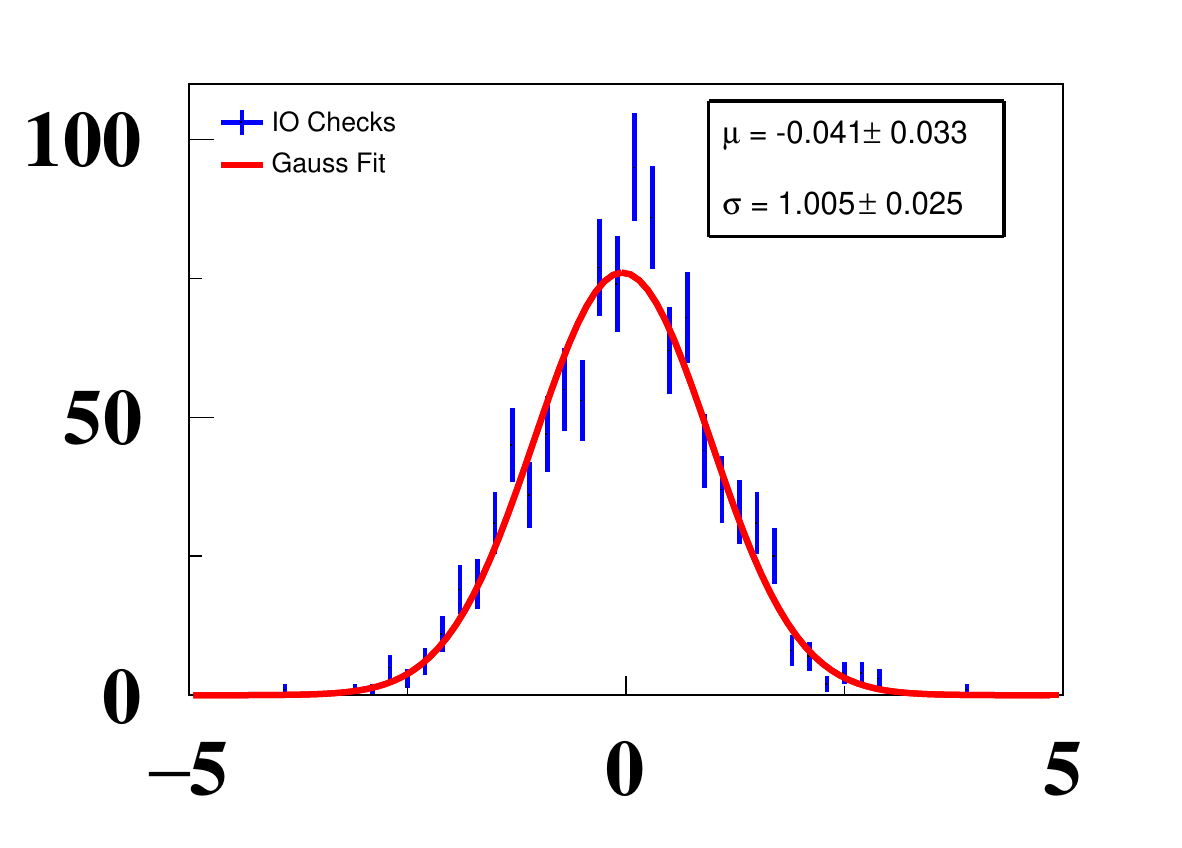}\label{afbbpull}}
    \subfigure[]{\includegraphics[width=0.3\textwidth]{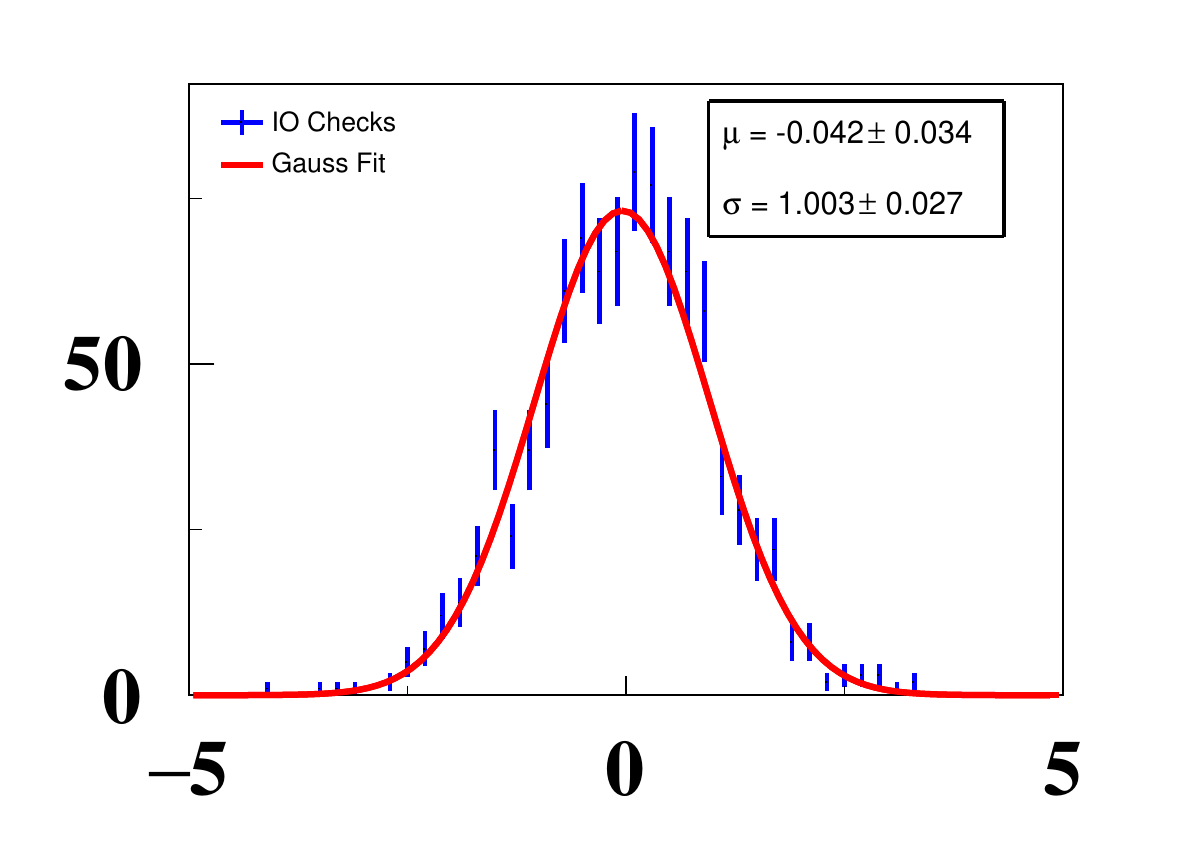}\label{afbcpull}}
    \subfigure[]{\includegraphics[width=0.3\textwidth]{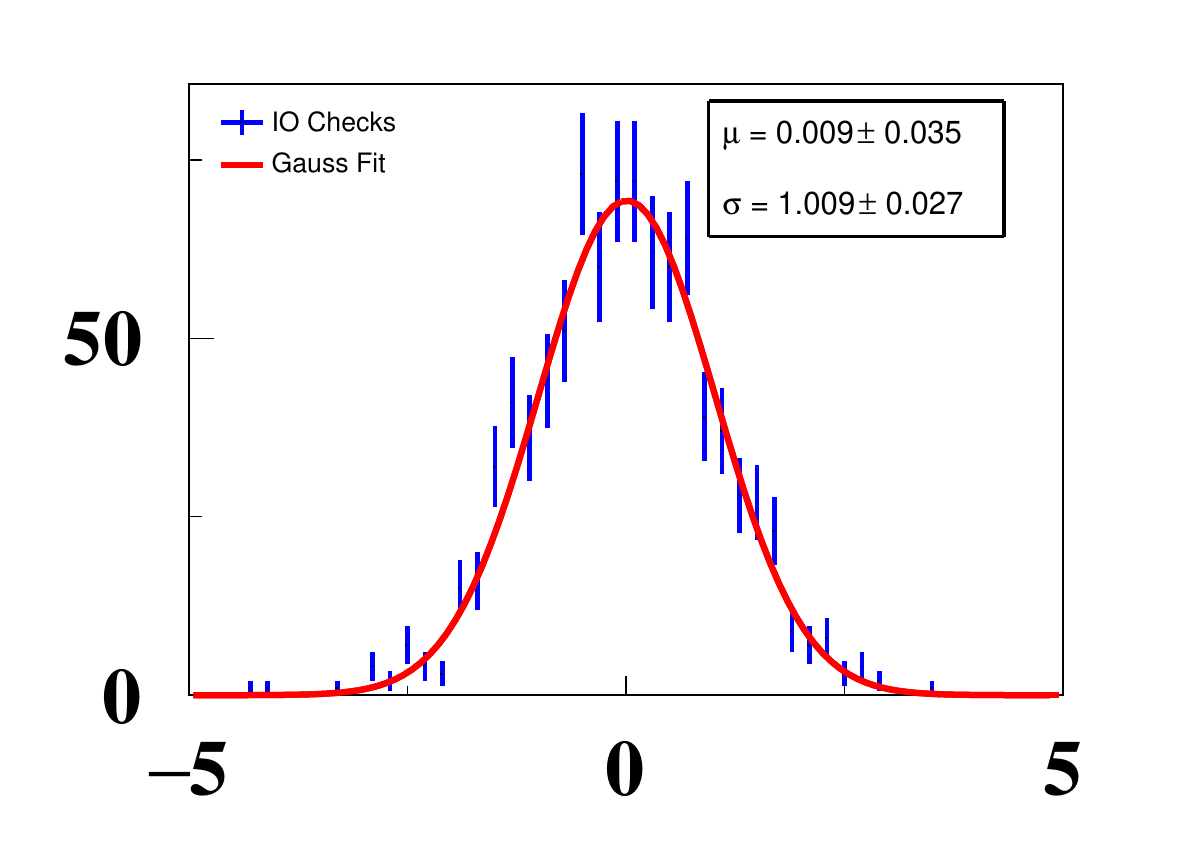}\label{afbspull}}
    \caption{Pull distributions of \(A_{FB}\) for the \(b\) (left), \(c\) (middle), and \(s\) (right) quarks.}
    \label{fig:afbpull}
\end{figure}

To estimate the statistical precision of tera $Z$ at the future electron-positron circular collider and joint flavor and charge identification, we generate 1000 toy Monte Carlo samples. The resulting pull distributions, shown in Fig.~\ref{fig:afbpull}, are well described by standard normal distributions, confirming that the fit uncertainties are correctly estimated and that the extraction procedure is unbiased.

The relative uncertainties for \(A_{FB}^b\), \(A_{FB}^c\), and \(A_{FB}^s\) are summarized in Tab.~\ref{tab:relativeAFB}. In this work, they are \(1.2\times10^{-5}\), \(1.9\times10^{-5}\), and \(1.7\times10^{-5}\), respectively, all at the \(10^{-5}\) level. These results are first compared with the present world averages~\cite{PDG}, which are \(1.6\times10^{-2}\), \(5.0\times10^{-2}\), and \(1.48\times10^{-1}\), respectively, showing an improvement of about three orders of magnitude. In addition, the FCC-ee projections~\cite{FCC:2025lpp,Selvaggi:2025kmd} are normalized to the same number of events. The scaled uncertainties are \(3.3\times10^{-5}\), \(5.6\times10^{-5}\), and \(6.0\times10^{-5}\), respectively, while the relative uncertainties obtained in this work are smaller. Possible reasons for this improvement  include the differential distributions used in the fit and the implementation of state-of-the-art deep learning.

Among these, the better precision of $\delta A_{FB}^b$ compared to $\delta A_{FB}^c$ is expected, due to the higher tagging efficiency and larger cross section of $b$ jets. Interestingly, $\delta A_{FB}^s$ also achieves better precision than $\delta A_{FB}^c$, which can be attributed to the non-negligible tagging efficiency of $s$ jets combined with its larger production cross section relative to $c$ jets. Consequently, the most dramatic improvement — nearly a factor of 8000 — is observed in the $s$-quark channel. This remarkable advancement is primarily due to higher statistical resolution and improved event reconstruction efficiency, providing a crucial foundation for future precision tests of the electroweak sector of the SM and for probing new physics scenarios.
\begin{table}[htbp]
    \centering
    \caption{The relative uncertainties of the \(A_{FB}\) for \(b\), \(c\), and \(s\) quarks. Results from this work are compared with the world averages and the FCC-ee reference values. All values are in units of \(10^{-3}\). The FCC-ee reference values are taken from Refs.~\cite{FCC:2025lpp,Selvaggi:2025kmd} and normalized to the same number of events.}

    \begin{tabular}{cccc}
    \toprule
    \toprule
            &  This work  & world averages& FCC-ee ref.\\
    \midrule
       $\delta A_{FB}^b$  &    0.012  &   16    & 0.033\\
       $\delta A_{FB}^c$  &    0.019  &   50    & 0.056\\
       $\delta A_{FB}^s$  &    0.017  &   148   & 0.060\\
    \bottomrule
    \bottomrule
    \end{tabular}
    \label{tab:relativeAFB}
\end{table}

\subsection{Measurement of $\sin^2{\theta^{\rm eff}_W}$}

As derived in the introduction (Eqs.~\ref{afb_sin2}--\ref{effective_couplings}), the flavor-specific forward-backward asymmetry $A_{\text{FB}}^f$ is related to the effective weak mixing angle $\sin^2\theta_W^{\text{eff}}$ via the asymmetry parameters $\mathcal{A}_e$ and $\mathcal{A}_f$.
To extract $\sin^2\theta_W^{\text{eff}}$ from the simulated data, we perform a binned extended maximum likelihood fit to the differential cross section in Eqn.~\ref{afbequ-gli} and Eqn.~\ref{crosssection}. 
The similar likelihood function is constructed as in Eqn.~\ref{afblikelihood}.
By maximizing this likelihood, we determine $\sin^2\theta_W^{\text{eff}}$. For simplicity, we work at tree level and do not include higher-order electroweak corrections, effectively treating $\sin^2\theta^{\rm eff}_W = \sin^2\theta_{\rm eff}^{\rm lept}=\sin^2\theta_W$. 

To evaluate the improvement achieved in this work, we compare it with the current best precision from LEP and SLC and, at the level of event-normalized precision, with the FCC-ee projection. The current best precision of $\sin^2\theta_{\rm eff}^{\rm lept}$ measurement from LEP and SLC are at the $10^{-3}$ level, as shown in Tab.~\ref{tab:pubsin2tw}. The sensitivity obtained from $A_{FB}^{0,b}$ is better than that from $A_{FB}^{0,l}$, because the cross section for quark final states is larger than that for leptonic decays. Due to improvements in both statistical precision and analysis methods, the relative uncertainties achieved in this work are reduced by about three orders of magnitude, as listed in Tab.~\ref{tab:relativesintW}. For a further comparison, the FCC-ee study~\cite{FCC:2025lpp} projects a relative precision of \(4.2\times10^{-6}\) under the same normalization. The relative statistical uncertainty obtained here is somewhat smaller. The reasons for this improvement are similar to those behind the \(A_{FB}\) measurements. In addition, the FCC-ee projection is only based on the muon channel, whereas this work uses quark final states, which have a larger analyzing power for $\sin^2\theta_W^{\text{eff}}$~\cite{Kuhn:1996ug} and therefore provide better statistical precision.
\begin{table}[htbp]
    \centering
    \caption{The published results for $\sin^2\theta_{\rm eff}^{\rm lept}$. }
    \begin{tabular}{ccc}
    \toprule
    \toprule
      &  $\sin^2\theta_{\rm eff}^{\rm lept}$ & $\delta \sin^2\theta_{\rm eff}^{\rm lept}$ ($10^{-3}$)\\
    \midrule
    LEP, $A_{FB}^{0,b}$  & 0.23221$\pm$0.00029 & 1.3\\
    LEP, $A_{FB}^{0,l}$  & 0.23099$\pm$0.00053 & 2.3\\
    SLC, $A_{LR}$ &        0.23098$\pm$0.00026 & 1.2\\
    LEP+SLC     &          0.23153$\pm$0.00016 & 0.70\\
    \bottomrule
    \bottomrule
    \end{tabular}
    \label{tab:pubsin2tw}
\end{table}
\begin{table}[htbp]
    \centering
    \caption{The relative uncertainties (in units of $10^{-6}$) of $\sin^2\theta_{\rm eff}^{\rm lept}$ with unpolarized beam. The last column is extrapolated from Ref.~\cite{FCC:2025lpp}, which is extrapolated from $A_{FB}^{\mu\mu}$ measurement.  }
    \begin{tabular}{ccccc}
    \toprule
    \toprule
            &   $b$ & $c$ & $s$ & FCC-ee\\
    \midrule
    $\delta \sin^2\theta_{\rm eff}^{\rm lept}$ & 1.0 & 1.5 & 1.4 &4.2\\
    \bottomrule
    \bottomrule
    \end{tabular}
    \label{tab:relativesintW}
\end{table}

\subsection{Extension to polarization  scenario}
The power of beam polarization for electroweak precision measurements was convincingly demonstrated by the SLD experiment. As shown in Tab.~\ref{tab:pubsin2tw}, the effective weak mixing angle $\sin^2\theta_W^{\rm eff}$ measured at SLD with less statistics using a polarized electron beam achieved a precision comparable to — and in some respects exceeding — the combination of unpolarized LEP measurements. This success was made possible by the left-right asymmetry $A_{LR}$, which provides a clean and direct probe of the electroweak coupling $\mathcal{A}_e$ with reduced systematic uncertainties. Building on this legacy, the AGORA baseline design includes an optional polarized electron beam with a projected polarization of $P_e = 70\%$, offering a similar opportunity for high-precision measurements.

\begin{figure}[htbp]
    \centering
    \includegraphics[width=0.8\linewidth]{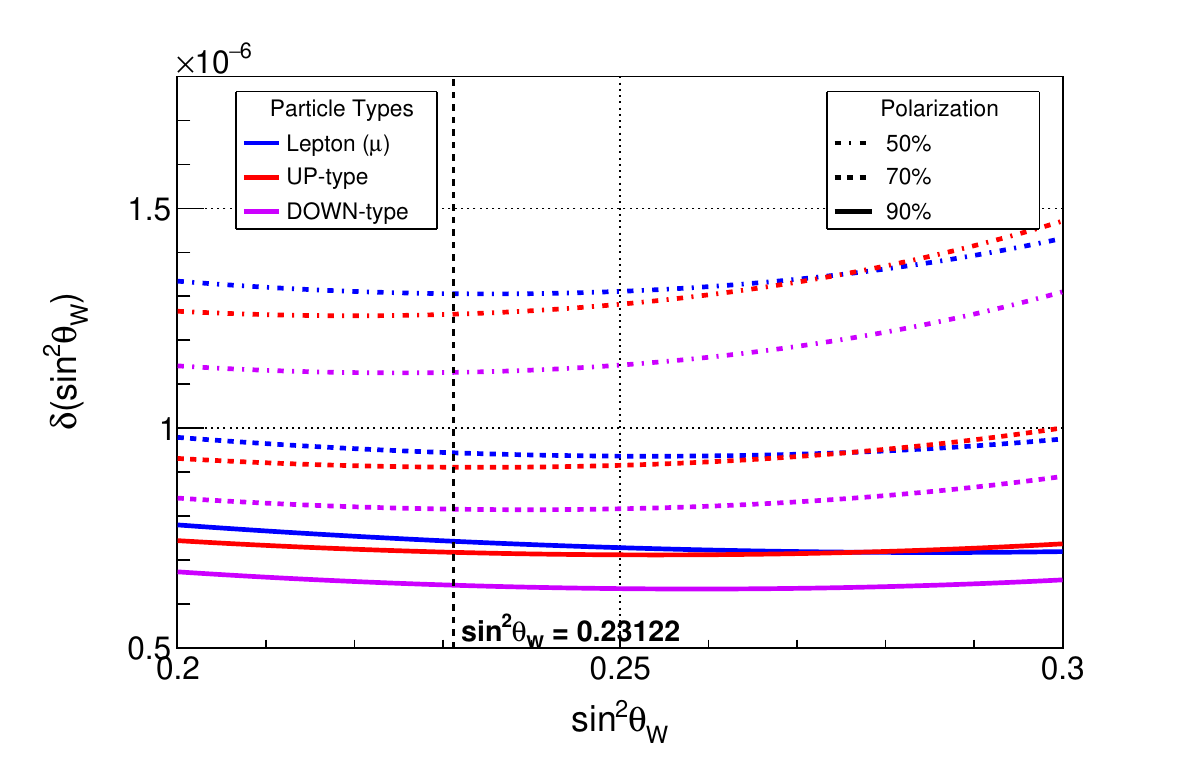}
    \caption{Projected precision $\delta(\sin^2\theta_W^{\rm eff})$ from $A_{LR}$ measurements for different final states and polarization levels. Different particle types are distinguished by line colors: blue for leptons, red for up-type quarks, and purple for down-type quarks. Different polarization levels of the initial electron beam are distinguished by line styles: dash-dotted for $50\%$, dashed for $70\%$, and solid for $90\%$. The vertical dashed line indicates the current world-average value $\sin^2\theta_W^{\rm eff} = 0.23122$.}
    \label{fig:polaFI}
\end{figure}

We estimate the expected precision of $\sin^2\theta_W^{\rm eff}$ measurements using the Fisher information method. Three final states (lepton, up-quark, down-quark) and three electron beam polarization levels ($50\%$, $70\%$, $90\%$) are considered.
Figure~\ref{fig:polaFI} shows $\delta(\sin^2\theta_W^{\rm eff})$ as a function of $\sin^2\theta_W^{\rm eff}$. Different colors represent different final-state particle types (blue: lepton, red: up-quark, purple: down-quark), and different line styles represent different polarization levels (dash-dotted: $50\%$, dashed: $70\%$, solid: $90\%$).

Higher beam polarization significantly improves measurement precision, reducing $\delta(\sin^2\theta_W^{\rm eff})$ by approximately $30\%$--$40\%$ when increasing polarization from $50\%$ to $90\%$. And down-type quarks yield slightly better precision due to their larger production cross section.

It's easy to get the bin-by-bin number of left(right)-handed events,
\begin{equation}
    N_{L(R),i,j}^{\text{exp}}=\mathcal{L}\Delta\sum_k\sigma_{L(R),i,j}\epsilon_{i,j,k},
\end{equation}
where \(i\) is the bin index, $j=\{b, c,s,u,d\}$, $k=\{b, \bar{b}, c,\bar{c},s,\bar{s},u,\bar{u},d,\bar{d}\}$, $\mathcal{L}$ is the integrated luminosity, $\Delta$ is the bin size, \(\epsilon_{i,j,k}\) is the efficiency of a $k$-jet is selected as $j$-jet in $i$th bin, $\sigma_{L(R),i,j}$ is the cross section with left(right)-polarization in $i$th bin. In this context, the extended likelihood is 
\begin{equation}
    \mathcal{L}(\sin^2\theta_W^{\mathrm{eff}},N_{L,j}^{\mathrm{prod}},N_{R,j}^{\mathrm{prod}})=\prod_{i}\frac{\mu_{L,i,j}^{n_{L,i,j}}e^{-\mu_{L,i,j}}}{n_{L,i,j}!}\times\frac{\mu_{R,i,j}^{n_{R,i,j}}e^{-\mu_{R,i,j}}}{n_{R,i,j}!},
\end{equation}
$n_{L(R),i,j}$ and $\mu_{L(R),i,j}=N_{L(R),i,j}^{\mathrm{exp}}$ are the observed and expected numbers of left(right)-hand events in the $i$th bin, respectively. And $N_{L(R),j}^{\mathrm{prod}}=\sum_i\mu_{L(R),i,j}$.

The results in Table~\ref{tab:relativepolasintW} reveal several key features. First, as expected, higher beam polarization leads to better precision for all quark flavors, with the uncertainty decreasing monotonically from $P_e=0.5$ to $P_e=0.8$. Second, $b$-jets achieve the best precision among the three flavors, benefiting from their higher production cross section. Third, $c$-jets show intermediate precision, while $s$-jets are the most challenging. 

Compared to the unpolarized scenario, where the $c$ sensitivity to $\sin^2\theta_W^{\rm eff}$ is $1.5 \times 10^{-6}$, the polarized beam with $P_e=0.7$ improves this to $0.63 \times 10^{-6}$, representing a factor of more than two improvement. The achievable precision is tightly coupled to the performance of the joint flavor and charge identification algorithm, which could cause efficiency and background contamination; consequently, ongoing improvements in joint flavor and charge identification will lead to corresponding gains in the sensitivity of the polarized beam analysis. 

\begin{table}[htbp]
    \centering
        \caption{The relative uncertainties (in units of $10^{-6}$) of $\sin^2\theta_W^{\rm eff}$ with polarized beam.}

    \begin{tabular}{ccccc}
    \toprule
    \toprule
    $P_e$   & 0.5 & 0.6 & 0.7  & 0.8\\
    \midrule
       $b$  &    0.51  &0.50& 0.49&0.48\\
       $c$  &    0.66  &0.65& 0.63&0.61\\
       $s$  &    0.83  &0.82& 0.81&0.79\\
    \bottomrule
    \bottomrule
    \end{tabular}
    \label{tab:relativepolasintW}
\end{table}

\subsection{Discussion of systematic uncertainties}

The projections presented above are only statistical. At a precision of the level of $10^{-5}$ for $A_{FB}$ and  $10^{-6}$ for $\sin^2\theta_W^{\rm eff}$, respectively, the control of systematic uncertainties will become the dominant challenge. Several important sources will be addressed, and their impacts are summarized in Tab.~\ref{tab:sys_summary}.

\begin{table}[htbp]
\centering
\caption{Summary of key systematic uncertainties.}
\label{tab:sys_summary}
\begin{tabular}{lcc}
\toprule
\toprule
\textbf{Source} & $A_{\text{FB}}$ & $\sin^2\theta_W^{\rm eff}$ \\
\midrule
Beam energy      & $1.7\times10^{-6}$ & $1.0\times10^{-6}$ \\
Luminosity       & $1.8\times10^{-6}$ & $3.4\times10^{-7}$ \\
Polarization     &  - & $1.7\times10^{-5}$ \\
QCD corrections  & $10^{-4}$          & $10^{-4}$ \\
\bottomrule
\bottomrule
\end{tabular}
\end{table}

\textbf{Detector modeling.} Imperfections in tracking efficiency, momentum resolution, calorimeter response, and noises can bias the reconstructed jet kinematics and charge assignment. The ParT algorithm itself is sensitive to the particle level features; any mismatch between data and simulation in detector resolution, particle identification, reconstruction efficiency, and so on, will translate directly into tagging bias. Detailed detector simulations with sufficiently large control samples will be required to calibrate these effects. 

\textbf{Flavor-tagging calibration.} 
The efficiency and mistag rates for each quark flavor must be measured from data with precision matching the statistical power. This can be achieved using high-purity control samples, such as $Z \to q\bar{q}$ events.  A straightforward choice is taking a half the data as control sample, therefore, the efficiency and mistag rates could be controlled to the same level of the statistical uncertainty. Any residual effect would directly affect the extracted $A_{\text{FB}}$ and $\sin^2\theta_W^{\rm eff}$, but the total size could be at a precision of the level of $10^{-5}$ for $A_{FB}$ and  $10^{-6}$ for $\sin^2\theta_W^{\rm eff}$, respectively.

\textbf{Beam energy and polarization.} The forward-backward asymmetry is sensitive to the center-of-mass energy through $\sin^2\theta_W^{\rm eff}$. The systematic uncertainty from beam energy is estimated to be $1.7\times10^{-6}$ for $A_{FB}$ and $1.0\times10^{-6}$ for $\sin^2\theta_W^{\rm eff}$. For the polarized beam scenario, the average polarization $P_e$ must be measured with high accuracy, as any uncertainty propagates directly into the measurement of $\mathcal{A}_e$ and thus $\sin^2\theta_W^{\rm eff}$. Assuming a $0.1\%$ relative uncertainty on the polarization, the corresponding systematic uncertainty is $1.7\times10^{-5}$. While the systematic uncertainty in the luminosity measurement itself is at the $10^{-4}$ level~\cite{Smiljanic:2020wvt}, its effect on the $A_{FB}$ and $\sin^2\theta_W^{\rm eff}$ measurements, after error propagation, is $1.8\times10^{-6}$ and $3.4\times10^{-7}$, respectively.

\textbf{Background contamination.} While the $Z \to \tau^+\tau^-$ background is effectively suppressed, residual contributions from two-photon processes and other four-fermion events remain. The uncertainty in the normalization and shape of these backgrounds must be controlled to a level well below the statistical precision.

\textbf{Beamstrahlung effects.}  These effects in jet final states at a circular electron positron collider are expected to be negligible due to the low beamstrahlung parameter~\cite{FCC:2018evy}. The associated systematic uncertainty — mainly from mis-modeling of photon emission — is well below the sub-percent level and does not affect jet energy, direction, or identification. Thus, beamstrahlung can be safely ignored as a background in precision jet analyses.

\textbf{QCD and hadronization modeling.} The angular distributions used in the fits assume perfect parton-level kinematics. Final-state QCD radiation, initial-state radiation, and hadronization effects can distort these distributions. The systematic uncertainty from QCD corrections is estimated to be at the $10^{-4}$ level~\cite{AlcarazMaestre:2020fmp}. These effects must be modeled into next generation event generators, which must be validated and tuned with high statistics data. 
It would expected improved in next decades. 

Addressing these systematic uncertainties will require a combination of accelerator operation and monitoring, advanced detector calibration, data-driven methods, close integration between simulation and data, and high-order theoretical calculation. The feasibility of achieving the statistical precision demonstrated here will ultimately depend on the success of these efforts.

\section{Summary and discussion}
\label{sec:conclusion}

This study investigates the statistical sensitivity to flavor-specific forward-backward asymmetries and the effective weak mixing angle at a future circular electron-positron colliders, using the AGORA detector setup. The analysis uses fully simulated and reconstructed hadronic $Z$ decays and employs the ParticleTransformer for joint flavor and charge identification in ten quark and antiquark categories. The tagging working points are optimized for the asymmetry measurements, and the resulting angular distributions are analyzed with a binned likelihood fit.

Under the assumed luminosity and analysis conditions, the projected relative statistical uncertainties on $A_{\mathrm{FB}}^b$, $A_{\mathrm{FB}}^c$, and $A_{\mathrm{FB}}^s$ are $1.2\times10^{-5}$, $1.9\times10^{-5}$, and $1.7\times10^{-5}$, respectively. Using a common effective-angle parameterization of the electron and quark couplings within each fit, the corresponding relative statistical uncertainties on $\sin^2\theta_W^{\mathrm{eff}}$ are $1.0\times10^{-6}$, $1.5\times10^{-6}$, and $1.4\times10^{-6}$. These determinations are obtained separately from the three flavor channels. The toy-MC studies support the statistical closure of the extraction procedure within the assumed fit model.

Under the assumed luminosity and analysis conditions, the projected relative statistical uncertainties on \(A_{\mathrm{FB}}^b\), \(A_{\mathrm{FB}}^c\), and \(A_{\mathrm{FB}}^s\) are \(1.2\times10^{-5}\), \(1.9\times10^{-5}\), and \(1.7\times10^{-5}\), respectively. Using a common effective-angle parameterization of the electron and quark couplings within each fit, the corresponding relative statistical uncertainties on \(\sin^2\theta_W^{\mathrm{eff}}\) are \(1.0\times10^{-6}\), \(1.5\times10^{-6}\), and \(1.4\times10^{-6}\). These determinations are obtained separately from the three flavor channels. The toy-MC studies support the statistical closure of the extraction procedure within the assumed fit model. Our results are significantly better than those of the FCC-ee due to sophisticated analysis method and the help of modern deep learning approaches. 

A longitudinally polarized electron-beam scenario is also investigated.
We scan the electron-beam polarization over the range $P_e=50\%$--$80\%$. The projected uncertainty on $\sin^2\theta_W^{\mathrm{eff}}$ decreases steadily as the polarization increases. For the $b$, $c$, and $s$ channels, it decreases from approximately $(0.51,\,0.66,\,0.83)\times10^{-6}$ at $P_e=50\%$ to $(0.48,\,0.61,\,0.79)\times10^{-6}$ at $P_e=80\%$. These results are better than the corresponding unpolarized uncertainties, showing that polarized running improves the projected statistical precision in all three channels.

We have made a preliminary estimate of several possible
systematic uncertainties. The main experimental contributions,
such as detector response, flavor-tagging calibration, beam
energy, luminosity, and polarization, should in principle be
controlled through detector calibration and data-driven studies.
Our estimates suggest that they could be reduced to a level
comparable to the projected statistical uncertainties. Theoretical
uncertainties are currently a more serious concern. In particular,
the estimated effects of QCD radiation, hadronization, and
electroweak radiative corrections are substantially larger than
the projected experimental statistical uncertainties. Further
theoretical studies are therefore needed to improve the modeling
and reduce these uncertainties.

Polarized running may help constrain some systematic effects by providing an additional measurement of the electron coupling and a useful comparison with the unpolarized results. It also requires precise calibration of the beam polarization and the relative luminosity of the two polarization samples. Quantifying the associated experimental and theoretical uncertainties will be essential for determining the precision that can ultimately be achieved.

\acknowledgments

This work was supported by the Basic Ability Improvement Project for Young and Middle-aged Teachers in Guangxi (Grant No. 2023KY0707).


\bibliographystyle{JHEP}
\bibliography{biblio.bib}


\end{document}